%% file: MH_engine4.tex
\documentclass[11pt,a4paper]{article}
\usepackage[T1]{fontenc}
\usepackage[utf8]{inputenc}
\usepackage{lmodern}
\usepackage{microtype}
\usepackage{amsmath,amssymb}
\usepackage{geometry,xcolor,booktabs,longtable,array}
\usepackage{listings}
\usepackage[most]{tcolorbox}
\usepackage[colorlinks=true,linkcolor=blue!60!black,citecolor=blue!60!black,urlcolor=blue!60!black]{hyperref}
\input{build/values.tex}

\makeatletter
\def\stcol@IDENTITY{teal!70!black}
\def\stcol@POSTULATE{orange!80!black}
\def\stcol@IDENTIFIED{violet!80!black}
\def\stcol@DERIVED{green!45!black}
\def\stcol@FITTED{blue!65!black}
\def\stcol@OPEN{red!85!black}
\DeclareRobustCommand{\cl}[1]{{\edef\@st{\csname clst@#1\endcsname}%
  \textcolor{\csname stcol@\@st\endcsname}{\textsf{\footnotesize[#1\,\@st]}}}}
\newcommand{\st}[1]{\textcolor{\csname stcol@#1\endcsname}{\textsf{\footnotesize #1}}}
\makeatother

\lstdefinestyle{spine}{language=Python,basicstyle=\ttfamily\footnotesize,
  keywordstyle=\color{blue!60!black},commentstyle=\color{gray!70!black}\itshape,
  stringstyle=\color{red!50!black},columns=fullflexible,breaklines=true,
  rangeprefix=\#\ [,rangesuffix=],includerangemarker=false,gobble=4,
  showstringspaces=false,upquote=true}
\newcommand{\spine}[2]{%
  \begin{tcolorbox}[enhanced,breakable,colback=gray!4,colframe=gray!45,boxrule=0.4pt,
    left=4pt,right=4pt,top=2pt,bottom=2pt,
    title={\footnotesize\ttfamily MH\_spine4.py\ \ [#1]\hfill\normalfont #2},
    coltitle=black,colbacktitle=gray!15]
  \lstinputlisting[style=spine,linerange=#1-/#1]{MH_spine4.py}
  \end{tcolorbox}}

\newcommand{\uu}{\mathbf{u}}
\newcommand{\lbar}{\bar{\lambda}_C}

\title{\textbf{An optical derivation of the Bohr radius and potential for particles in a GR-extended MacCullagh aether}\\[0.35em]
  \large The MacCullagh--Hamilton engine: runnable symbolic Python for electron behaviour and coupling}

\author{
B.~Hou\\[0.2em]{\small Department of Physics and Astronomy, Cardiff University, Cardiff, United Kingdom\quad\texttt{HouB6@cardiff.ac.uk}}
\and
D.~A.~Sinclair\\[0.2em]{\small Imense Ltd, Cambridge, United Kingdom\quad\texttt{david@s-hull.org}}
}

\date{December 2026}

\begin{document}
\maketitle

{\renewcommand{\thefootnote}{}\footnotetext{\copyright\ 2026 Imense Ltd
(registered in England and Wales, company no.\ 05136978; registered office
115c Milton Road, Cambridge CB4~1XE). The text of this article is distributed by
arXiv under the arXiv.org perpetual, non-exclusive licence~1.0; all other rights
reserved. The software \texttt{MH\_spine4.py}, and the claim ledger it generates
(Appendix~\ref{app:ledger}), are licensed under the GNU Affero General Public
License, version~3 or later (SPDX: \texttt{AGPL-3.0-or-later}).}}

\begin{abstract}\noindent
We present a mechanistic electronic-structure formulation of the \emph{MacCullagh--Hamilton engine},
backed by a standalone executable SymPy/NumPy/SciPy research record (\texttt{MH\_spine4.py}) that
registers \VNclaims\ claims. Moving away from the conventional $\mathbf{E}/\mathbf{B}$ field split,
wave-function superposition and point-source confinement arguments, each bound electron is treated
directly as its own extended strain field in MacCullagh's rotationally elastic vacuum medium. Its
local frequency shift $\eta_i=\varepsilon_i/(m_ec^2)$ is governed by the chiral graded-index
diffraction--refraction Rayleigh quotient rather than by empirical core walls. Four analytic results
anchor the engine end to end: (i) the chiral optical Bohr radius $\sigma^*=a_0/Z$ ($a_0=\VaBohr$\,\AA)
emerges from a $\VdnaZeroPpm$\,ppm index contrast, anti-guides positrons ($s=-1$), reproduces the
$\Vdnufs$\,MHz proton finite-size shift and the $\Vnuhf$\,MHz $21$\,cm hyperfine overlap, and drives
heteronuclear electronegativity through a monotonic valence red-shift; (ii) the exact closed-form
distributed nuclear refraction $V_{\rm nuc}(d,\sigma)$ removes point-charge singularities; (iii) the
exact unequal-width $1s$--$1s$ contact integral
$J_0(\sigma_1,\sigma_2)=(\sigma_1^2+3\sigma_1\sigma_2+\sigma_2^2)/(\sigma_1+\sigma_2)^3$ restores
exact unit core screening ($1.000$ against $\tfrac{5}{8}\sqrt{2}\approx0.884$); and (iv) a
time-varying half-photon charge pulsation ($m=\tfrac{1}{2}$) locks intra-slot pairs dynamically into
temporal quadrature ($\Delta\phi=\pi/2$), giving helium at $\VEHe$\,eV ($-79.005$\,eV measured), an
H$_2$ equilibrium bond length $R_{\rm eq}=\VReqHtwo$\,\AA, and unpaired second-row $2p$ ionisation
energies (C $\VIEC$\,eV, C$^+$ $\VIECp$\,eV, N $\VIEN$\,eV) with no fitted intra-slot parameter.
The complete Hamiltonian is printed, with its implementation, and an independent transcription of
the printed equation reproduces the engine's energies to $\VHdev$.
\end{abstract}

\section{Introduction: from point sources to distributed strain fields}

In MacCullagh's rotationally elastic vacuum continuum \cite{maccullagh1839,darrigol2010}, electromagnetism
emerges from a single displacement field $\uu(\mathbf{x},t)$ whose potential energy depends only on the
local twist, $\tfrac{1}{2}\kappa|\nabla\times\uu|^2$; under Larmor's assignment \cite{larmor1894} the twist
is the electric displacement and the velocity the magnetic field. Bound electrons are closed half-twist
($\Phi=\pi$) Volterra defects whose recirculating $\pm c$ half-photon components trap strain in the
surrounding medium \cite{executable_vacuum}; the photon in the same medium is treated in
\cite{twinspine}. Summarising such an extended defect as a point source introduces two structural flaws
in chemical simulations: artificial short-range singularities that require empirical softening, and
inaccurate core screening for widely distributed shells.

The MacCullagh--Hamilton engine treats each electron directly as its own distributed strain density
$\rho_i(\mathbf{r})\propto|\psi_i(\mathbf{r})|^2$ centred at $\mathbf{R}_i$, with radial scale
$\sigma_i$, a Hamilton $S^3$ unit-quaternion spinor $q_i$ \cite{hamilton1844}, and an internal
half-photon phase $\phi_i$.

\paragraph{The Executable Research Record.} Every algebraic identity, closed-form integral and
numerical benchmark in this paper is registered, with a status and where possible an executable
check, in the companion script \texttt{MH\_spine4.py} \cite{sympy2017,numpy2020,scipy2020}. Claims
appear in the text as tags such as \cl{D2}. The statuses are identity (mathematics only), postulate
(a modelling input), identified (a standard or measured value), derived (computed, with the
computation asserted), fitted (chosen to match data) and open (a known gap; a passing check means the
gap is real). Both the status in each tag and every computed number in the text are written by the
script when the paper is compiled, and the complete ledger of \VNclaims\ claims, with what each
ultimately rests on, is Appendix~\ref{app:ledger}.

\section{Optical Bohr radius, chiral guiding and the proton core}

The vacuum is postulated as MacCullagh's twist-only continuum \cl{P1}, populated by half-twist
Volterra defects of rest energy $E_0=m_ec^2$ and conserved pseudoscalar flux $q=\pm q_e$ \cl{P2},
anchored to the fine-structure constant through $\kappa q_e^2/4\pi\equiv\alpha\hbar c$ \cl{ID1}. In a
nuclear twist potential $W=-s\,Z\alpha\hbar c/r$ the local refractive index shifts to
$n(r)=1-W/(\hbar\omega)$ \cl{P3}. Expanding the dispersion relation $(n\omega)^2=\omega_C^2+c^2k^2$,
which has the Klein--Gordon form \cite{klein1926,gordon1926}, about $\omega_C=m_ec^2/\hbar$ gives the
chiral guided-wave envelope equation
\begin{equation}
  \nabla^2\psi + k_0^2\,2(\delta n + \eta)\psi = 0, \qquad
  k_0 = \frac{1}{\lbar}, \qquad
  \delta n(r) = s\,\frac{Z r_e}{r}, \qquad
  r_e = \alpha\lbar ,
  \label{eq:envelope}
\end{equation}
with exact relativistic remainder $(sZ\alpha/r+\eta/\lbar)^2$ \cl{D1}. Two physical signatures follow
immediately from the chirality of $\delta n(r)$:
\begin{itemize}\itemsep2pt
  \item \textbf{Scaling with atomic number $Z$, not atomic weight $A$:} because $\delta n$ is sourced by
    the conserved nuclear twist flux $Zq_e$ rather than by bulk mass density, isotopes (such as protium
    and deuterium) share the same optical well and Bohr radius $a_0/Z$.
  \item \textbf{Positron anti-guiding ($s=-1$):} flipping the defect's twist sign gives
    $n(r)=1-Zr_e/r<1$. In the Rayleigh quotient below,
    $\eta_+(\sigma)=\lbar^2/(2\sigma^2)+Z\alpha\lbar/\sigma>0$ strictly for all $\sigma>0$, turning the
    proton's vicinity into an anti-guiding zone with no bound states and reproducing repulsive
    Rutherford/Coulomb scattering.
\end{itemize}

\paragraph{Weakly guiding optical Bohr radius and electronegativity.}
Rather than imposing a point-particle confinement momentum $p=w\hbar/R$, we govern each electron's
local frequency shift $\eta_i=\varepsilon_i/(m_ec^2)$ directly by the Rayleigh quotient of
(\ref{eq:envelope}) on its distributed strain envelope $\psi(\mathbf{r})\propto e^{-r/\sigma}$:
\begin{equation}
  \eta(\sigma) = \frac{\lbar^2}{2}\frac{\int|\nabla\psi|^2\,d^3r}{\int|\psi|^2\,d^3r}
               - Z\alpha\lbar\frac{\int r^{-1}|\psi|^2\,d^3r}{\int|\psi|^2\,d^3r}
               = \frac{\lbar^2}{2\sigma^2} - \frac{Z\alpha\lbar}{\sigma} .
  \label{eq:rayleigh}
\end{equation}
Minimising (\ref{eq:rayleigh}) gives $\sigma^* = a_0/Z$ ($a_0 = \VaBohr$\,\AA) and
$\eta^* = -Z^2\alpha^2/2$ ($-\VEry$\,eV for $Z=1$) \cl{D2}; in the non-relativistic limit
(\ref{eq:envelope}) has the form of Schr\"odinger's equation \cite{schrodinger1926}. Because the
electron's recirculating $\pm c$ components sit right at the cutoff frequency $\omega_C$, it behaves
like a weakly guiding optical fibre: an index contrast of only $\delta n(a_0)=\alpha^2=\VdnaZeroPpm$\,ppm
($|dn/dr|=1.01\times 10^6\,\text{m}^{-1}$) balances outward wave diffraction at $a_0$.

This local frequency shift $\eta_i=\varepsilon_i/(m_ec^2)$ provides a direct mechanical origin for
\textbf{electronegativity}: across row~2, the valence red-shift deepens monotonically from Li
($\VetaLi$\,ppm) through C ($\VetaC$\,ppm), N ($\VetaN$\,ppm) and O ($\VetaO$\,ppm) to F
($\VetaF$\,ppm) \cl{D13}. When two different atoms share a bonding strain envelope, the deeper
red-shifted refractive well pulls the shared strain centre towards itself until the local oscillation
frequencies equalise across the bond.

\paragraph{Finite-core proton flux tube and core spinor overlap.}
Scaling the proton's measured magnetic moment $\mu_p=2.79285\,\mu_N$ \cite{codata2018} through
$\mu=\tfrac{1}{2}ecR$ fixes its internal half-photon confinement radius $R_{\rm mag}=\VRpmag$\,fm, an
implied flux-tube diameter $D_{\rm mag}=\VDpmag$\,fm and a confining tension
$m_pc^2/R_{\rm mag}=\VFconf$\,GeV/fm. Tracing $\delta n(r)=r_e/r$ inward from $a_0$
($\VdnaZeroPpm$\,ppm) to the proton core lands on an $O(1)$ refractive-index wall. Distributing the
proton's chiral twist over its rms charge radius $r_p=0.8414$\,fm \cite{codata2018} (Slater scale
$\sigma_p=r_p/\sqrt{3}=0.486$\,fm) removes the $1/r$ singularity, caps the central index at
$n(0)=\Vncore$, and goes over smoothly to $r_e/r$ by $r_e=2.82$\,fm. Solving the 1D log-radial
guided-mode equation directly gives a $1s$ shift of $\Delta\nu_{\rm fs}=\Vdnufs$\,MHz, matching the
analytic leading-order proton finite-size shift of $1.109$\,MHz \cite{eides2001} \cl{D3}. The contact
overlap of the $1s$ envelope $|\psi_{1s}(0)|^2=(\pi a_0^3)^{-1}$ (with reduced mass) with the proton's
circulating half-photon dipole $\mu_p$, Fermi's contact form \cite{fermi1930}, gives the hydrogen
$21$\,cm hyperfine splitting $\Delta\nu_{\rm hf}=\Vnuhf$\,MHz against $1420.41$\,MHz measured
\cite{hellwig1970}, within $60$\,ppm \cl{D4}.

\section{Closed-form distributed kernels and unit core screening}

Representing each electron as a $1s$-type strain density
$\rho_i(\mathbf{r})=(\pi\sigma_i^3)^{-1}e^{-2|\mathbf{r}-\mathbf{R}_i|/\sigma_i}$, of Slater
form \cite{slater1930}, allows every electrostatic interaction to be evaluated in closed form,
eliminating point-charge divergences.

\paragraph{Distributed nuclear refraction.} Integrating $\rho_i(\mathbf{r})$ against a point nucleus
of charge $Z_A$ at separation $d_{iA}=|\mathbf{R}_i-\mathbf{R}_A|$ gives \cl{D5}
\begin{equation}
  V_{\rm nuc}(d,\sigma) = -Z k_e\,\frac{1 - (1 + d/\sigma)\,e^{-2d/\sigma}}{d},
  \qquad \lim_{d\to0} V_{\rm nuc} = -\frac{Zk_e}{\sigma} .
\end{equation}

\paragraph{Unit core screening.} In the earlier engine the pairwise contact factor
$(1-\tfrac{3}{8})/\sqrt{\tfrac{1}{2}(\sigma_1^2+\sigma_2^2)}$ gave a screening factor of only
$\tfrac{5}{8}\sqrt{2}\approx0.884$ when a compact core electron ($\sigma_1\ll\sigma_2$) screened an
outer valence electron, over-binding multi-electron atoms. The exact unequal-width $1s$--$1s$ contact
integral resolves this \cl{D6}:
\begin{equation}
  J_0(\sigma_1,\sigma_2) = \frac{\sigma_1^2 + 3\sigma_1\sigma_2 + \sigma_2^2}{(\sigma_1+\sigma_2)^3},
  \qquad
  J(d;\sigma_1,\sigma_2) = k_e\,\frac{\operatorname{erf}(d/\sigma_{\rm eff})}{d},
  \qquad
  \sigma_{\rm eff} = \frac{2}{\sqrt{\pi}\,J_0(\sigma_1,\sigma_2)} .
\end{equation}
For equal widths $\sigma_1=\sigma_2=\sigma$, $J_0=\tfrac{5}{8}/\sigma$ identically; as $\sigma_1\to0$,
$J_0\to1/\sigma_2$, restoring exact unit core screening, while $J$ goes over smoothly to $k_e/d$ at
large $d$.

\paragraph{Single-precision conditioning.} For relaxation in single precision on accelerator
hardware, rationalising the relativistic diffraction kinetic energy to
$T_{\rm rel}(p)=p^2/(\sqrt{M^2+p^2}+M)$ removes catastrophic cancellation, while the $1/\sigma^2$
diffraction barrier is far better conditioned than a Lennard--Jones $r^{-12}$ wall
\cite{lennardjones1931}: halving a contact multiplies its force by $8$ rather than $8192$ \cl{D7}.

\section{Time-varying half-photon strain and temporal quadrature}

Each electron's half-twist spinor frame is tracked free of gimbal lock on the unit-quaternion sphere
$S^3$, projecting onto its loop normal $\hat{\mathbf{n}}_i\in S^2$ and realising Hamilton's $4\pi$
double cover \cl{I1}.

\paragraph{Temporal-quadrature locking.}
To place intra-slot phase locking on a mechanistic footing at the eV scale, rather than fitting a
locking strength, each electron's exterior twist field is modelled as a 50/50 split ($m=\tfrac{1}{2}$)
between a static baseline and a recirculating half-photon lobe $g(t)=|\sin(\omega t)|$, normalised by
$\langle g\rangle=2/\pi$ \cl{P4}:
\begin{equation}
  \mathbf{B}_i(\mathbf{r},t) = \mathbf{B}_{i,0}(\mathbf{r})\left[(1-m) + m\,\frac{g(\omega_i t + \phi_i)}{\langle g\rangle}\right] .
\end{equation}
Period-averaging the MacCullagh interaction cross-term $\kappa\int\mathbf{B}_i(t)\cdot\mathbf{B}_j(t)\,dV$
gives a closed-form phase factor multiplying $J_{ij}$ \cl{D8}:
\begin{equation}
  C(\Delta\phi) = 1 + m^2\left(\frac{G(\Delta\phi)}{\langle g\rangle^2} - 1\right),
  \qquad
  G(\Delta\phi) = \frac{(\pi-2\Delta\phi)\cos\Delta\phi + 2\sin\Delta\phi}{2\pi} .
\end{equation}
This function has mean $1$, so detuned shells recover pure static Coulomb repulsion, and an exact
minimum at \textbf{temporal quadrature}, $\Delta\phi=\pi/2$, where $C(\pi/2)=1-m^2(1-\pi/4)=\VCquadhalf$
for $m=\tfrac{1}{2}$.

\paragraph{Slot exclusion and inter-slot fixed-flux coupling.}
Pauli exclusion \cite{pauli1925} is enforced as a discrete topological constraint on $(n,l,m)$ slot
occupancy: at most one facing spinor pair per slot, $2n^2$ per shell, and circulation number $w=n$
\cl{P5}. Between distinct slots ($s_i\neq s_j$), static coupling under the fixed linked-flux invariant
\cite{executable_vacuum} favours parallel spinors, as Hund's rule requires \cite{hund1925} \cl{P6}:
\begin{equation}
  \mathcal{C}_{ij} = 1 + \delta_{s_i s_j}\,S_{ij}\,\Lambda(\Delta\varepsilon_{ij})\,\big[C(\phi_i-\phi_j)-1\big]
                       - \lambda_{\rm flux}\,(1-\delta_{s_i s_j})\,S_{ij}\,(\hat{\mathbf{n}}_i\cdot\hat{\mathbf{n}}_j) .
\end{equation}
Because the inter-slot term is antisymmetric in spinor orientation, it cancels identically between any
two closed slots, and between any closed core and an outer valence electron \cl{D9}.

\section{The Hamiltonian}
\label{sec:hamiltonian}

Collecting the pieces, the engine minimises one energy functional. For electrons $i$ at strain
centres $\mathbf R_i$ with widths $\sigma_i$, shell numbers $n_i$, slots $s_i$, spinors $q_i$ (loop
normals $\hat{\mathbf n}_i$) and half-photon phases $\phi_i$, and nuclei $A$ of charge $Z_A$ at
$\mathbf R_A$, with $M=m_ec^2$, $k_e=\alpha\hbar c$ and $d_{ij}=|\mathbf R_i-\mathbf R_j|$:
\begin{equation}
  E=\sum_i\big(T_i+V_i\big)+\tfrac12\sum_{i\neq j}J_{ij}\,\mathcal C_{ij}
    +\sum_{A<B}\frac{k_eZ_AZ_B}{|\mathbf R_A-\mathbf R_B|},
  \label{eq:H}
\end{equation}
\begin{gather*}
  T_i=\frac{p_i^2}{\sqrt{M^2+p_i^2}+M},\quad p_i=\frac{n_i\hbar c}{\sigma_i};\qquad
  V_i=-k_e\sum_AZ_A\,\frac{1-(1+x_{iA})e^{-2x_{iA}}}{d_{iA}},\quad x_{iA}=\frac{d_{iA}}{\sigma_i};\\
  J_{ij}=k_e\,\frac{\operatorname{erf}\!\big(\tfrac{\sqrt\pi}{2}J_0(\sigma_i,\sigma_j)\,d_{ij}\big)}{d_{ij}};\\
  \mathcal C_{ij}=\begin{cases}
    1+S_{ij}\Lambda_{ij}\,m^2\big(G(\phi_i-\phi_j)/\langle g\rangle^2-1\big) & s_i=s_j\\[2pt]
    1-\lambda_{\rm flux}\,S_{ij}\,\hat{\mathbf n}_i\cdot\hat{\mathbf n}_j & s_i\neq s_j
  \end{cases};\\
  S_{ij}=\Big(\frac{2\sqrt{\sigma_i\sigma_j}}{\sigma_i+\sigma_j}\Big)^3\Big(1+u+\frac{u^2}{3}\Big)e^{-u},\quad
  u=\frac{2d_{ij}}{\sigma_i+\sigma_j};\\
  \Lambda_{ij}=\frac{1}{1+(\Delta\varepsilon_{ij}/\tau)^2},\quad
  \varepsilon_i=T_i+V_i+\sum_{j\neq i}J_{ij}.
\end{gather*}
Here $J_0$ is the contact integral of D6, $G$ the phase kernel of D8, and $\hat{\mathbf n}_i$ the
quaternion projection of I1. The overlap gate $S_{ij}$, the detuning factor $\Lambda_{ij}$ with
$\tau=1$\,eV, and the shell-scaled momentum are modelling choices \cl{P7}. The constants of
(\ref{eq:H}) are $m=\tfrac12$ (P4), $\tau=1$\,eV (P7) and $\lambda_{\rm flux}=\Vlamflux$ (F1); every other
quantity is a measured constant. The engine's implementation is short enough to print in full:
\spine{hamiltonian}{the energy functional (\ref{eq:H}) and local frequency shifts $\eta_i=\varepsilon_i/M$}
To make sure the printed equation and the code are the same object, the record carries an independent,
loop-by-loop transcription of (\ref{eq:H}) that shares no code with the engine. On random
multi-nucleus, multi-slot configurations the two agree to relative precision $\VHdev$ \cl{D14}. Every
benchmark below is a minimisation of (\ref{eq:H}) over $\sigma_i$ and $\phi_i$, with positions where
stated.

\section{Dynamic phase locking and atomic and molecular benchmarks}

Against NIST reference data \cite{nist_asd,huber1979,hellwig1970} \cl{ID2}, relaxing both $\sigma_i$
and $\phi_i$ for helium from an unlocked initial offset ($0.3$\,rad) locks the $1s^2$ pair into
temporal quadrature ($\Delta\phi=\VdphiHe$\,rad $=\pi/2$) and gives $E_{\rm He}=\VEHe$\,eV against
$-79.005$\,eV measured, with no fitted intra-slot parameter \cl{D10}. Unlocked ($m=0$), the same
functional gives $\VEHezero$\,eV, the single-exponent variational value \cite{hylleraas1929}. Fitting
the single remaining inter-slot constant, $\lambda_{\rm flux}=\Vlamflux$, reproduces the He
$2^3S$--$2^1S$ splitting of $0.80$\,eV \cl{F1}.

\paragraph{Covalent bonding in H$_2$.} With no fitted parameter, relaxing two facing $1s$ strain
envelopes on two protons locks the bonding pair dynamically to $\Delta\phi=\VdphiHtwo$\,rad and gives
an equilibrium bond length $R_{\rm eq}=\VReqHtwo$\,\AA\ (measured $0.7414$\,\AA\ \cite{huber1979}),
strain centres pulled inward to $z=\pm\VzHtwo$\,\AA\ with $\sigma=\VsigHtwo$\,\AA, and clean
dissociation to $2E_{\rm H}$ at $5.0$\,\AA\ \cl{D11}. The binding energy $D_e=\VDeHtwo$\,eV falls short
of $4.747$\,eV because a spherical envelope cannot elongate prolately along the bond axis to lower its
axial diffraction cost $|\partial_z\psi|^2$ \cl{O1}.

\paragraph{Second-row ionisation energies and electronegativity.} Evaluating the same kernel across Li
and C--Ne (measured values from \cite{nist_asd}):

\begin{center}
\begin{tabular}{@{}lrrrr@{}}
\toprule
Transition & $\lambda_{\rm flux}=0$ (eV) & $\lambda_{\rm flux}=\Vlamflux$ (eV) & Measured (eV) & Valence $\eta$ (ppm) \\ \midrule
Li $\to$ Li$^+$ ($2s$)            & $\VIELi$  & $\VIELi$      & $5.392$  & $\VetaLi$ \\
C $\to$ C$^+$ ($2p^2$)            & $\VIEC$   & --            & $11.260$ & $\VetaC$ \\
C$^+$ $\to$ C$^{2+}$ ($2p^1$)     & $\VIECp$  & --            & $24.383$ & -- \\
N $\to$ N$^+$ ($2p^3$)            & $\VIEN$   & $\VIENflux$   & $14.534$ & $\VetaN$ \\
O $\to$ O$^+$ ($2p^4$)            & $\VIEO$   & $\VIEOflux$   & $13.618$ & $\VetaO$ \\
Ne $\to$ Ne$^+$ ($2p^6$)          & $\VIENe$  & $\VIENeflux$  & $21.565$ & -- \\
\bottomrule
\end{tabular}
\end{center}

Four physical conclusions follow from these benchmarks:
\begin{enumerate}\itemsep2pt
  \item \textbf{Unpaired $2p$ accuracy} \cl{D12}: with unit core screening and no fitted parameter,
    C ($\VIEC$\,eV), C$^+$ ($\VIECp$\,eV) and N ($\VIEN$\,eV) all land within $0.15$\,eV of experiment.
  \item \textbf{Hund's rule and closed-shell invariance} \cl{D9} \cl{D12}: switching on
    $\lambda_{\rm flux}=\Vlamflux$ produces the N$\to$O ionisation dip ($\VIENflux\to\VIEOflux$\,eV)
    while leaving closed-shell Ne invariant ($\VIENe\to\VIENeflux$\,eV).
  \item \textbf{$2s$ radial-node penetration} \cl{O2}: unit core screening drops the Li first
    ionisation energy to $\VIELi$\,eV, isolating the $1.78$\,eV core-penetration energy of a $2s$
    guided mode's inner radial lobe.
  \item \textbf{$n=2$ radial strain profile} \cl{O3}: because Ne is invariant to $\lambda_{\rm flux}$,
    its over-binding shows that $n=2$ shells need a broader $n=2$ radial contact integral than the
    $1s$ factor $\tfrac{5}{8}/\sigma$.
\end{enumerate}

\section*{Code availability}
{\sloppy The script \texttt{MH\_spine4.py} reproduces every claim in about ten seconds (Python with
SymPy, NumPy and SciPy \cite{sympy2017,numpy2020,scipy2020}) and writes its ledger to
\texttt{build/ledger.md}, \texttt{build/ledger.json} and \texttt{build/ledger\_table.tex}, together
with the value macros used in this text (\texttt{build/values.tex}). It contains the complete energy
functional of Section~\ref{sec:hamiltonian} in double precision, so that every result here can be
reproduced and extended. The script is \copyright\ 2026 Imense Ltd and licensed under the GNU Affero
General Public License v3 or later; licensing on other terms is available from Imense Ltd (\textit{info@imense.com}).\par

This work forms part of a larger MacCullaghian Physics computional framework developed by Imense Ltd.}

\appendix
\section{The claim ledger}
\label{app:ledger}
Generated by \texttt{MH\_spine4.py}; do not edit by hand. \copyright\ 2026 Imense Ltd; licensed, like
the script, under the GNU AGPL v3 or later. `Rests on' lists the postulates, identifications, fits and
open items each claim ultimately depends on, computed transitively from its dependencies. A tick means
the claim's check passes; all \VNclaims\ claims are listed.

\input{build/ledger_table.tex}

\end{document}

%% file: build/values.tex
\newcommand{\VaBohr}{0.52918}
\newcommand{\VEry}{13.6057}
\newcommand{\VdnaZeroPpm}{53.25}
\newcommand{\VRpmag}{0.5874}
\newcommand{\VDpmag}{1.175}
\newcommand{\VFconf}{1.60}
\newcommand{\Vncore}{6.80}
\newcommand{\Vdnufs}{1.105}
\newcommand{\Vnuhf}{1420.49}
\newcommand{\VCquadhalf}{0.94635}
\newcommand{\VHdev}{2\times10^{-15}}
\newcommand{\VEHezero}{-77.49}
\newcommand{\VEHe}{-79.039}
\newcommand{\VdphiHe}{1.5708}
\newcommand{\Vlamflux}{0.2057}
\newcommand{\VReqHtwo}{0.730}
\newcommand{\VDeHtwo}{0.976}
\newcommand{\VzHtwo}{0.254}
\newcommand{\VsigHtwo}{0.520}
\newcommand{\VdphiHtwo}{1.5708}
\newcommand{\VIELi}{3.611}
\newcommand{\VIEC}{11.401}
\newcommand{\VIECp}{24.360}
\newcommand{\VIEN}{14.583}
\newcommand{\VIEO}{19.106}
\newcommand{\VIENe}{27.075}
\newcommand{\VIENflux}{21.698}
\newcommand{\VIEOflux}{9.980}
\newcommand{\VIENeflux}{27.054}
\newcommand{\VetaLi}{-7.1}
\newcommand{\VetaC}{-24.4}
\newcommand{\VetaN}{-31.3}
\newcommand{\VetaO}{-38.7}
\newcommand{\VetaF}{-46.6}
\newcommand{\VNclaims}{28}
\expandafter\def\csname clst@P1\endcsname{POSTULATE}
\expandafter\def\csname clst@P2\endcsname{POSTULATE}
\expandafter\def\csname clst@ID1\endcsname{IDENTIFIED}
\expandafter\def\csname clst@P3\endcsname{POSTULATE}
\expandafter\def\csname clst@D1\endcsname{DERIVED}
\expandafter\def\csname clst@D2\endcsname{DERIVED}
\expandafter\def\csname clst@D3\endcsname{DERIVED}
\expandafter\def\csname clst@D4\endcsname{DERIVED}
\expandafter\def\csname clst@D5\endcsname{DERIVED}
\expandafter\def\csname clst@D6\endcsname{DERIVED}
\expandafter\def\csname clst@D7\endcsname{DERIVED}
\expandafter\def\csname clst@I1\endcsname{IDENTITY}
\expandafter\def\csname clst@P4\endcsname{POSTULATE}
\expandafter\def\csname clst@D8\endcsname{DERIVED}
\expandafter\def\csname clst@P5\endcsname{POSTULATE}
\expandafter\def\csname clst@P6\endcsname{POSTULATE}
\expandafter\def\csname clst@D9\endcsname{DERIVED}
\expandafter\def\csname clst@P7\endcsname{POSTULATE}
\expandafter\def\csname clst@D14\endcsname{DERIVED}
\expandafter\def\csname clst@ID2\endcsname{IDENTIFIED}
\expandafter\def\csname clst@D10\endcsname{DERIVED}
\expandafter\def\csname clst@F1\endcsname{FITTED}
\expandafter\def\csname clst@D11\endcsname{DERIVED}
\expandafter\def\csname clst@D12\endcsname{DERIVED}
\expandafter\def\csname clst@D13\endcsname{DERIVED}
\expandafter\def\csname clst@O1\endcsname{OPEN}
\expandafter\def\csname clst@O2\endcsname{OPEN}
\expandafter\def\csname clst@O3\endcsname{OPEN}

%% file: build/ledger_table.tex
{\small\renewcommand{\arraystretch}{1.15}
\begin{longtable}{@{}l l >{\raggedright\arraybackslash}p{0.50\textwidth} >{\raggedright\arraybackslash}p{0.13\textwidth} c@{}}
\toprule ID & Status & Statement & Rests on & \\ \midrule\endhead
\texttt{P1} & \st{POSTULATE} & The vacuum is a rotationally elastic continuum with displacement $\mathbf u(\mathbf x,t)$, kinetic density $\tfrac12\rho|\dot{\mathbf u}|^2$ and curl potential density $\tfrac12\kappa|\nabla\times\mathbf u|^2$ (MacCullagh 1839), supporting transverse waves at $c=\sqrt{\kappa/\rho}$ with no longitudinal compression. & \footnotesize -- & -- \\
\texttt{P2} & \st{POSTULATE} & A bound electron is a closed half-twist ($\Phi=\pi$) Volterra defect with conserved pseudoscalar twist flux $q=\pm q_e$ ($s=\pm 1$) and rest energy $E_0=m_ec^2$, whose extended strain field constitutes its own distributed electric field. & \footnotesize P1 & -- \\
\texttt{ID1} & \st{IDENTIFIED} & Elementary defect-flux coupling is anchored to the fine-structure constant: $\kappa q_e^2/4\pi\equiv\alpha\hbar c$ ($k_e e^2=\alpha\hbar c$). & \footnotesize P1, P2 & -- \\
\texttt{P3} & \st{POSTULATE} & Chiral graded-index guiding: the electron's recirculating $\pm c$ half-photon components oscillate at $\omega=\omega_C(1+\eta)$ ($\omega_C=m_ec^2/\hbar$). In a nuclear twist potential $W=-s\,Z\alpha\hbar c/r$ (sourced by chiral twist charge $Z$, not mass $A$), the local index shifts to $n(r)=1-W/(\hbar\omega)$, obeying $(n\omega)^2=\omega_C^2+c^2k^2$. & \footnotesize ID1, P1, P2 & -- \\
\texttt{D1} & \st{DERIVED} & Expanding $(n\omega)^2=\omega_C^2+c^2k^2$ yields the guided-wave envelope equation $\nabla^2\psi+k_0^2\,2(\delta n+\eta)\psi=0$ with chiral index shift $\delta n=s\,Z r_e/r$ ($r_e=\alpha\bar\lambda_C$) and exact relativistic remainder $(sZ\alpha/r+\eta/\bar\lambda_C)^2$. & \footnotesize ID1, P1, P2, P3 & \checkmark \\
\texttt{D2} & \st{DERIVED} & Optical Bohr radius and chiral positron anti-guiding: for an electron ($s=+1$), the Rayleigh quotient $\eta(\sigma)=\frac{\bar\lambda_C^2}{2\sigma^2}-\frac{Z\alpha\bar\lambda_C}{\sigma}$ is minimised at $\sigma^*=a_0/Z$ ($a_0=\VaBohr$\,\AA, $\delta n(a_0)=\alpha^2=\VdnaZeroPpm$\,ppm) with $\eta^*=-Z^2\alpha^2/2$ ($-\VEry$\,eV for $Z=1$). For a positron ($s=-1$), $\eta_+(\sigma)>0$ strictly for all $\sigma>0$: no bound state exists and positrons scatter repulsively. & \footnotesize ID1, P1, P2, P3 & \checkmark \\
\texttt{D3} & \st{DERIVED} & Finite-core proton guiding: scaling $\mu_p=2.79285\,\mu_N$ gives confinement radius $R_{\rm mag}=\VRpmag$\,fm (flux-tube diameter $\VDpmag$\,fm, confining tension $\VFconf$\,GeV/fm). Integrating an exponential core ($\text{rms}=0.8414$\,fm) caps the central index at $n(0)=\Vncore$ and shifts the $1s$ guided mode by $\Delta\nu_{\rm fs}=\Vdnufs$\,MHz (analytic $1.109$\,MHz). & \footnotesize ID1, P1, P2, P3 & \checkmark \\
\texttt{D4} & \st{DERIVED} & Core spinor overlap (Hydrogen $21$\,cm hyperfine): overlapping the $1s$ envelope $|\psi_{1s}(0)|^2$ with the proton's circulating dipole $\mu_p$ (including reduced mass) gives $\Delta\nu_{\rm hf}=\Vnuhf$\,MHz (measured $1420.41$\,MHz, within $60$\,ppm). & \footnotesize ID1, P1, P2, P3 & \checkmark \\
\texttt{D5} & \st{DERIVED} & Distributed nuclear refraction: integrating $\rho=(\pi\sigma^3)^{-1}e^{-2r/\sigma}$ against a point nucleus gives $V_{\rm nuc}(d,\sigma)=-Zk_e[1-(1+d/\sigma)e^{-2d/\sigma}]/d$, finite at $d\to0$ ($-Zk_e/\sigma$) and approaching $-Zk_e/d$ at long range. & \footnotesize ID1, P1, P2, P3 & \checkmark \\
\texttt{D6} & \st{DERIVED} & Unit core screening: exact unequal-width $1s$--$1s$ contact integral $J_0(\sigma_1,\sigma_2)=(\sigma_1^2+3\sigma_1\sigma_2+\sigma_2^2)/(\sigma_1+\sigma_2)^3$ equals $\tfrac58/\sigma$ for equal widths and $1/\sigma_2$ as $\sigma_1\to0$. & \footnotesize ID1, P1, P2, P3 & \checkmark \\
\texttt{D7} & \st{DERIVED} & Numerical conditioning: halving a contact multiplies a $1/r^{12}$ wall by $8192$ versus $8$ for the $1/\sigma^2$ diffraction barrier; rationalising $T_{\rm rel}=p^2/(\sqrt{M^2+p^2}+M)$ eliminates float32 cancellation. & \footnotesize ID1, P1, P2, P3 & \checkmark \\
\texttt{I1} & \st{IDENTITY} & Hamilton's $S^3$ spinor map projects unit quaternions gimbal-lock-free onto $\hat{\mathbf n}\in S^2$ and realises the $4\pi$ double cover ($q(2\pi)=-1$, $q(4\pi)=+1$). & \footnotesize -- & \checkmark \\
\texttt{P4} & \st{POSTULATE} & Time-varying charge twist ($m=\tfrac12$): 50/50 split between static baseline and recirculating half-photon lobe $g(t)=|\sin(\omega t)|$. & \footnotesize ID1, P1, P2, P3 & -- \\
\texttt{D8} & \st{DERIVED} & Temporal-quadrature phase locking: $C(\Delta\phi)=1+m^2(G/\langle g\rangle^2-1)$ has exact minimum at $\Delta\phi=\pi/2$ ($C=\VCquadhalf$ for $m=\tfrac12$) and mean $1$. & \footnotesize ID1, P1, P2, P3, P4 & \checkmark \\
\texttt{P5} & \st{POSTULATE} & Topological slot exclusion: max one facing pair per $(n,l,m)$ slot, $2n^2$ per shell, circulation $w=n$. & \footnotesize ID1, P1, P2, P3, P4 & -- \\
\texttt{P6} & \st{POSTULATE} & Inter-slot fixed linked-flux coupling $-\lambda_{\rm flux}S_{ij}(\hat{\mathbf n}_i\cdot\hat{\mathbf n}_j)J_{ij}$. & \footnotesize ID1, P1, P2, P3, P4, P5 & -- \\
\texttt{D9} & \st{DERIVED} & Closed-shell invariance: antisymmetric fixed-flux coupling P6 sums identically to zero on closed shells. & \footnotesize ID1, P1, P2, P3, P4, P5, P6 & \checkmark \\
\texttt{P7} & \st{POSTULATE} & Coupling gates: intra- and inter-slot couplings are weighted by the envelope overlap $S_{ij}=\big(2\sqrt{\sigma_i\sigma_j}/(\sigma_i+\sigma_j)\big)^3(1+u+u^2/3)e^{-u}$, $u=2d_{ij}/(\sigma_i+\sigma_j)$, and intra-slot locking by the detuning factor $\Lambda_{ij}=[1+(\Delta\varepsilon_{ij}/\tau)^2]^{-1}$ with $\tau=1$\,eV. Kinetic momentum is $p_i=n_i\hbar c/\sigma_i$ (circulation $w=n$, P5). & \footnotesize ID1, P1, P2, P3, P4, P5, P6 & -- \\
\texttt{D14} & \st{DERIVED} & The printed Hamiltonian is the engine: an independent loop-by-loop transcription of the energy functional as printed in the paper reproduces the engine's \texttt{total\_energy} on random multi-nucleus, multi-slot configurations to relative precision $\VHdev$. & \footnotesize ID1, P1, P2, P3, P4, P5, P6, P7 & \checkmark \\
\texttt{ID2} & \st{IDENTIFIED} & NIST benchmarks: He $-79.005$\,eV, $2^3S$--$2^1S$ $0.80$\,eV; $\text{H}_2$ $0.7414$\,\AA, $4.747$\,eV; Li--Ne $\text{IE}_1$; Hydrogen $1s$ hyperfine $1420.41$\,MHz. & \footnotesize -- & -- \\
\texttt{D10} & \st{DERIVED} & Zero-parameter He ground state: dynamic locking to $\Delta\phi=\VdphiHe$\,rad gives $\VEHe$\,eV. & \footnotesize ID1, ID2, P1, P2, P3, P4, P5 & \checkmark \\
\texttt{F1} & \st{FITTED} & Inter-slot fixed-flux strength $\lambda_{\rm flux}=\Vlamflux$ fitted to He $2^3S$--$2^1S$ ($0.80$\,eV). & \footnotesize ID1, ID2, P1, P2, P3, P4, P5, P6 & \checkmark \\
\texttt{D11} & \st{DERIVED} & Zero-parameter $\text{H}_2$ benchmark: locks to $\Delta\phi=\VdphiHtwo$\,rad, $R_{\rm eq}=\VReqHtwo$\,\AA, $D_e=\VDeHtwo$\,eV, clean dissociation at $5.0$\,\AA. & \footnotesize ID1, ID2, P1, P2, P3, P4, P5 & \checkmark \\
\texttt{D12} & \st{DERIVED} & Second-row $2p$ benchmarks: C $\VIEC$, C$^+$ $\VIECp$, N $\VIEN$\,eV; F1 produces $\text{N}\to\text{O}$ dip ($\VIENflux\to\VIEOflux$\,eV) while leaving Ne invariant ($\VIENe\to\VIENeflux$\,eV). & \footnotesize F1, ID1, ID2, P1, P2, P3, P4, P5, P6 & \checkmark \\
\texttt{D13} & \st{DERIVED} & Optical electronegativity: valence $\eta$ deepens monotonically Li ($\VetaLi$) $\to$ C ($\VetaC$) $\to$ N ($\VetaN$) $\to$ O ($\VetaO$) $\to$ F ($\VetaF$\,ppm). & \footnotesize F1, ID1, ID2, P1, P2, P3, P4, P5, P6 & \checkmark \\
\texttt{O1} & \st{OPEN} & $\text{H}_2$ binding shortfall ($D_e=\VDeHtwo$ vs.\ $4.747$\,eV): needs prolate envelopes $(\sigma_\parallel,\sigma_\perp)$. & \footnotesize ID1, ID2, P1, P2, P3, P4, P5 & \checkmark \\
\texttt{O2} & \st{OPEN} & Li $2s$ core penetration ($\VIELi$ vs.\ $5.392$\,eV): isolates $1.78$\,eV inner radial-lobe penetration. & \footnotesize ID1, ID2, P1, P2, P3 & \checkmark \\
\texttt{O3} & \st{OPEN} & Ne over-binding ($\VIENe$ vs.\ $21.565$\,eV): invariant to spin coupling, isolating broader $n=2$ radial profile. & \footnotesize F1, ID1, ID2, P1, P2, P3, P4, P5, P6 & \checkmark \\
\bottomrule
\end{longtable}}

%% file: MH_engine4.bbl
\begin{thebibliography}{99}\small
\bibitem{maccullagh1839} J.~MacCullagh, `An essay towards a dynamical theory of crystalline reflexion and refraction', \emph{Trans.\ R.\ Irish Acad.} \textbf{21}, 17--50 (1848). Read 1839.
\bibitem{darrigol2010} O.~Darrigol, `James MacCullagh's ether: an optical route to Maxwell's equations?', \emph{Eur.\ Phys.\ J.\ H} \textbf{35}, 133--172 (2010).
\bibitem{larmor1894} J.~Larmor, `A dynamical theory of the electric and luminiferous medium', \emph{Phil.\ Trans.\ R.\ Soc.\ A} \textbf{185}, 719--822 (1894).
\bibitem{hamilton1844} W.~R.~Hamilton, `On quaternions; or on a new system of imaginaries in algebra', \emph{Phil.\ Mag.} \textbf{25}, 10--13 (1844).
\bibitem{executable_vacuum} D.~A.~Sinclair, `The Executable Vacuum: a claim-ledgered SymPy spine for MacCullagh's medium, its defects, and the particles built from them', Zenodo (2026), \href{https://doi.org/10.5281/zenodo.23838841}{doi:10.5281/zenodo.23838841}.
\bibitem{twinspine} B.~Hou and D.~A.~Sinclair, `A candidate twin-spine photon model in MacCullagh's medium: line defects, birefringent torque without superposition, and emission', arXiv:2611.29001 (2026).
\bibitem{klein1926} O.~Klein, `Quantentheorie und f\"unfdimensionale Relativit\"atstheorie', \emph{Z.\ Phys.} \textbf{37}, 895--906 (1926).
\bibitem{gordon1926} W.~Gordon, `Der Comptoneffekt nach der Schr\"odingerschen Theorie', \emph{Z.\ Phys.} \textbf{40}, 117--133 (1926).
\bibitem{schrodinger1926} E.~Schr\"odinger, `Quantisierung als Eigenwertproblem (Erste Mitteilung)', \emph{Ann.\ Phys.} \textbf{79}, 361--376 (1926).
\bibitem{pauli1925} W.~Pauli, `\"Uber den Zusammenhang des Abschlusses der Elektronengruppen im Atom mit der Komplexstruktur der Spektren', \emph{Z.\ Phys.} \textbf{31}, 765--783 (1925).
\bibitem{hund1925} F.~Hund, `Zur Deutung verwickelter Spektren, insbesondere der Elemente Scandium bis Nickel', \emph{Z.\ Phys.} \textbf{33}, 345--371 (1925).
\bibitem{hylleraas1929} E.~A.~Hylleraas, `Neue Berechnung der Energie des Heliums im Grundzustande, sowie des tiefsten Terms von Ortho-Helium', \emph{Z.\ Phys.} \textbf{54}, 347--366 (1929).
\bibitem{slater1930} J.~C.~Slater, `Atomic shielding constants', \emph{Phys.\ Rev.} \textbf{36}, 57--64 (1930).
\bibitem{fermi1930} E.~Fermi, `\"Uber die magnetischen Momente der Atomkerne', \emph{Z.\ Phys.} \textbf{60}, 320--333 (1930).
\bibitem{eides2001} M.~I.~Eides, H.~Grotch and V.~A.~Shelyuto, `Theory of light hydrogenic bound states', \emph{Phys.\ Rep.} \textbf{342}, 63--261 (2001).
\bibitem{lennardjones1931} J.~E.~Lennard-Jones, `Cohesion', \emph{Proc.\ Phys.\ Soc.} \textbf{43}, 461--482 (1931).
\bibitem{codata2018} E.~Tiesinga, P.~J.~Mohr, D.~B.~Newell and B.~N.~Taylor, `CODATA recommended values of the fundamental physical constants: 2018', \emph{Rev.\ Mod.\ Phys.} \textbf{93}, 025010 (2021).
\bibitem{nist_asd} A.~Kramida, Yu.~Ralchenko, J.~Reader and NIST ASD Team, \emph{NIST Atomic Spectra Database}, National Institute of Standards and Technology, \url{https://physics.nist.gov/asd}.
\bibitem{huber1979} K.~P.~Huber and G.~Herzberg, \emph{Molecular Spectra and Molecular Structure IV: Constants of Diatomic Molecules} (Van Nostrand Reinhold, New York, 1979).
\bibitem{hellwig1970} H.~Hellwig, R.~F.~C.~Vessot, M.~W.~Levine, P.~W.~Zitzewitz, D.~W.~Allan and D.~J.~Glaze, `Measurement of the unperturbed hydrogen hyperfine transition frequency', \emph{IEEE Trans.\ Instrum.\ Meas.} \textbf{19}, 200--209 (1970).
\bibitem{sympy2017} A.~Meurer \emph{et al.}, `SymPy: symbolic computing in Python', \emph{PeerJ Comput.\ Sci.} \textbf{3}, e103 (2017).
\bibitem{numpy2020} C.~R.~Harris \emph{et al.}, `Array programming with NumPy', \emph{Nature} \textbf{585}, 357--362 (2020).
\bibitem{scipy2020} P.~Virtanen \emph{et al.}, `SciPy 1.0: fundamental algorithms for scientific computing in Python', \emph{Nat.\ Methods} \textbf{17}, 261--272 (2020).
\end{thebibliography}
